\documentclass[a4paper,fleqn]{cas-sc}

\usepackage[numbers]{natbib}
\usepackage{natbib}
\usepackage{physics}
\usepackage{graphicx}%
\usepackage{multirow}%
\usepackage{amsmath,amssymb,amsfonts}%
\usepackage{amsthm}%
\usepackage{mathrsfs}%
\usepackage[title]{appendix}%
\usepackage{xcolor}%
\usepackage{textcomp}%
\usepackage{manyfoot}%
\usepackage{booktabs}%
\usepackage{algorithm}%
\usepackage{algorithmicx}%
\usepackage{algpseudocode}%
\usepackage{listings}%
\usepackage{float}
\usepackage{caption}
\usepackage{subcaption}

\def\tsc#1{\csdef{#1}{\textsc{\lowercase{#1}}\xspace}}
\tsc{WGM}
\tsc{QE}

\begin{document}
\let\WriteBookmarks\relax
\def\floatpagepagefraction{1}
\def\textpagefraction{.001}

\shorttitle{}    

\shortauthors{}  

\title[mode=title]{Explainable ML-Driven Co-Optimization of Fractional Viscoelastic Properties and Metamaterial Geometry for Broadband Underwater Sound Absorption}

\tnotemark[1] 

\tnotetext[1]{} 

%

\author[1]{Pengyuan Ding}
\ead{py.ding@unimelb.edu.au}
\credit{conceptualization, methodology, software, validation, formal analysis, investigation, visualization, writing-original draft}

\author[2]{Hansani Weeratunge}
\ead{hansani.w@sliit.lk}
\credit{conceptualization, methodology, software, validation, formal analysis, investigation, visualization, writing-original draft}

\author[1]{Elnaz Hajizadeh}
\cormark[1]
\ead{ellie.hajizadeh@unimelb.edu.au}
\credit{ideation, conceptualization, supervision, writing - reviewing and editing, funding acquisition}

\affiliation[1]{organization={Soft Matter Informatics Research Group, Department of Mechanical Engineering, Faculty of Engineering and Information Technology, The University of Melbourne},
                city={Melbourne},
                country={Australia}}

\affiliation[2]{organization={Department of Mechanical Engineering, Sri Lanka Institute of Information Technology},
                city={Malabe},
                country={Sri Lanka}}

\cortext[1]{Corresponding author}

\begin{abstract}
Broadband low-frequency acoustic absorption is a fundamental challenge in underwater acoustic coating design due to the long wavelengths involved. While prior work has optimized the geometry of resonant inclusions, joint optimization of matrix viscoelastic behavior and inclusion geometry remains largely unexplored. We propose an inverse design framework that couples fractional Zener (FZ) constitutive parameters with void geometry in polyurethane matrix composites \cite{surface}. A finite element model, accelerated by a deep neural network surrogate (Pearson r = 0.995; 4,500× speedup), was combined with a genetic algorithm to identify a hypothetical viscoelastic property target together with its optimal geometric parameters for maximizing absorption from 100 Hz–10 kHz. SHapley Additive exPlanations (SHAP) interpretability analysis showed FZ parameters exert greater influence on performance than geometry, underscoring the primacy of viscoelastic tailoring. The optimized design achieved near-unity broadband absorption, with low-frequency absorption (<5 kHz) governed by backing-induced Fabry-Pérot resonance and higher frequencies dominated by inclusion-driven scattering and local resonance.
\end{abstract}


\begin{highlights}
\item Coupled optimization of viscoelastic properties and metamaterial geometry
\item SHAP identifies dominant material parameters governing acoustic absorption
\item DNN surrogate accelerates FEM-based inverse design by approximately \(9\times10^3\)
\end{highlights}


\maketitle


\section{Introduction}

Underwater acoustic coatings are widely used to reduce the acoustic signature of naval platforms, thereby lowering the risk of detection and improving operational safety. 
Rapid advances in sonar technologies have increased the demand for acoustic materials capable of effectively attenuating sound over the low-frequency range of 100 Hz–10 kHz, where the long wavelengths make broadband absorption particularly challenging.

As a result, state-of-the-art acoustic coatings become impractically thick, thereby increasing their structural resistance under hydrostatic pressure \cite{Hansani}. 
Polymer-based metamaterials with embedded resonant inclusions can be considered a promising solution to achieve sub-wavelength attenuation given their combined damping and resonant effects \cite{SHARMA2017}. Low-frequency absorption in these coatings is often improved by incorporating resonant inclusions, such as disk cavities \cite{Calvo2015}, cylindrical voids \cite{Ranjbar2024}, hard spheres \cite{MENG2012}, and combined void and hard configurations \cite{Sharma1}. We showed previously \cite{Hansani} that the acoustic performance of these metamaterials is strongly influenced by the viscoelasticity of the elastomeric matrix in combination with the size and layout of the embedded inclusions. Chang et al. optimized the complex elastic modulus \cite{stress1,stress3} based on wave propagation theory in multilayered media and demonstrated that acoustic absorption can be significantly enhanced through optimization of the complex viscoelastic moduli \cite{Chang2019gz, stress2}. However, these studies do not incorporate embedded inclusions. To date, no studies have simultaneously considered matrix viscoelasticity and inclusion geometry for absorption optimization.

Conventional material design commonly follows a forward design approach, in which designers iteratively explore the parameter space to identify materials with targeted properties. This process is often based on a brute force search guided by domain knowledge, intuition, or trial and error. However, as the number of design parameters increases, the number of possible parameter combinations grows exponentially, making such approaches increasingly inefficient, computationally expensive and impractical \cite{FEM2, anti}. 
To overcome these limitations, optimization-based inverse design strategies have been developed \cite{Weeratunge2023, kim2023}. In these approaches, a target performance metric is specified as an objective function, and metaheuristic optimization algorithms, such as genetic algorithm (GA) systematically traverse the design space by iteratively evaluating candidate configurations via a forward model and minimizing the discrepancy between predicted and target performance \cite{Hansani}. 
For blackbox problems, where the relationship between inputs and outputs cannot be expressed analytically, metaheuristic optimization methods such as GA and particle swarm optimization can be adapted. In particular, GA has received considerable attention due to its ability to efficiently identify near-optimal solutions for nonlinear and non-convex design problems \cite{MENG2012, GA_sph, Zhou2025}. Feng et. al. \cite{FENG20251} implemented a GA-based topology optimization algorithm to design a multi-material acoustic metamaterial. Due to the stochastic nature of the GA, the structures produced in each iterative loop varied, although the optimized structures demonstrated similar sound absorption performance. This feature has allowed the design of acoustic metamaterials to be no longer limited to a fixed structure and improved the diversity of the design of acoustic metamaterials \cite{FENG20251}. In comparison with certain swarm intelligence techniques, GA has also been reported to be less prone to premature convergence to local optima \cite{Katoch2021}. Although GAs are effective for exploring complex and non-convex design spaces, their slow convergence and requirement for a large number of iterations make them less suitable for optimization problems with expensive forward models.
More recently, machine learning assisted optimization techniques, such as Bayesian optimization \cite{abdolahi2025, abdolahi2026}, have emerged as effective alternatives to problems with limited computational budgets, as they can achieve high-quality solutions with a relatively small number of model evaluations \cite{MODUR2026}. However, their performance typically degrades with increasing dimensionality of the design space \cite{Weeratunge2025}.

While optimization algorithms guide the search for improved designs, forward models are required to evaluate the acoustic performance of each candidate. Both analytical and numerical forward models have been used in the literature to simulate the behavior of acoustic materials. Analytical models are typically restricted to simplified configurations and often require assumptions regarding the viscoelastic properties of the polymer matrix \cite{Leroy}. In contrast, numerical approaches such as Finite Element Modeling (FEM) are widely used to predict the acoustic performance of these coatings \cite{FEM2}. However, for high-dimensional design spaces, the iterative evaluation of high-fidelity forward models such as FEM becomes computationally prohibitive, as the computational cost grows exponentially with the number of design variables \cite{Hansani}. To mitigate this limitation, simplified forward models that approximate the behavior of high fidelity models have been often employed. One such approach is the Transfer Matrix Method (TMM), a computationally efficient technique widely used to analyze wave propagation in one dimensional systems across various physical domains, including acoustics, optics, and quantum mechanics \cite{Zhou2022}. TMM has been extensively applied to model the sound absorption characteristics of layered and composite acoustic structures, and previous studies have demonstrated that integrating TMM with optimization frameworks can significantly accelerate convergence \cite{TMM1}. Modur et al. \cite{MODUR2026} proposed a Bayesian inference–based inverse design framework for locally resonant acoustic coatings composed of voids and hard inclusions embedded in a viscoelastic matrix. An analytical forward model TMM was used to evaluate sound  absorption, while Bayesian model selection and parameter estimation were applied to determine the inclusion material, number of layers, and geometric parameters. Although this approach provides physical insight into resonance coupling in multilayer coatings, it relies on simplified analytical models and does not consider simultaneous optimization of matrix viscoelasticity and inclusion geometry \cite{MODUR2026}. 

Recent advances in machine learning (ML) have further enabled the development of surrogate modeling approaches that approximate computationally intensive simulations with substantially reduced computational cost. By learning from large datasets, ML-based surrogate models provide efficient predictive capabilities and can reveal complex relationships within high-dimensional design spaces that are difficult to capture using conventional techniques. Among them, deep neural networks (DNNs) have gained significant attention due to their strong capability to represent non-linear behaviors in complex physical systems \cite{GAO202510, Zhou2025, GAO2026}. Zhou et al. \cite{Zhou2025} developed a deep learning–accelerated inverse design framework in which a multi-objective optimization problem was formulated and solved using a GA. The optimization simultaneously targeted acoustic performance and lightweight, reflecting the importance of material mass reduction for energy efficiency and emission mitigation. Using the proposed approach, the authors reported an improvement of 4.84\% in the sound absorption coefficient while achieving an 18.98\% reduction in total material mass \cite{Zhou2025}.


A significant limitation of many ML models is their lack of interpretability, which makes it challenging to understand how individual input variables influence models output. This lack of transparency can restrict their adoption in applications where explainability is important for reliable decision-making. While inherently interpretable models, such as linear regression offer clear relationships between inputs and outputs, they often have less predictive accuracy compared to more complex models. To address this issue, several post hoc interpretation techniques have been developed to explain the behavior of black-box models by analyzing the relationship between input variables and predicted outcomes. Common approaches include partial dependence plots (PDP), individual conditional expectation (ICE), and local interpretable model-agnostic explanations (LIME). These methods provide either global or local explanations of model behavior, helping to make complex predictive models more transparent \cite{Salih}.

SHapley Additive exPlanations (SHAP) has emerged as a widely adopted framework for interpreting machine learning models, grounded in cooperative game theory \cite{SHAP}. In this framework, a model's prediction for a given input is decomposed into additive contributions from each input feature, where each contribution - the Shapley value - represents the average marginal effect of that feature across all possible subsets of features \cite{Khalid2023}. This decomposition provides both local explanations for individual predictions and global insights into overall model behavior by aggregating Shapley values across the dataset, making SHAP particularly well-suited for interrogating high-dimensional, nonlinear black-box models \cite{Merten2021, Weeratunge2025}. 

In our previous work \cite{Hansani}, we developed an experimentally validated FEM to simulate the acoustic behavior of polyurethane coatings with embedded voids \cite{Hansani, Ding2025}. In that study, the frequency-dependent viscoelastic properties of the polyurethane matrix were incorporated for the first time, enabling a more realistic prediction of acoustic performance. The analysis focused on identifying optimal geometrical parameters of the coating structure to maximize broadband sound absorption for specific polyurethane materials. The results showed that the optimal geometry was strongly dependent on the selected material, indicating that geometry and material properties cannot be considered independently when seeking the best acoustic performance. 

In the present study, the previous framework \cite{Hansani} is extended by jointly optimizing the geometric parameters of the inclusions and the viscoelastic material properties through the master curve representation. 
Specifically, the fractional Zener (FZ) constitutive equation parameters describing the viscoelastic behavior are treated as additional design variables alongside the geometric parameters. Unlike the previous study, where the material properties were fixed for each material, the present formulation allows the geometry and viscoelastic properties to be optimized simultaneously, thereby capturing their interaction within a unified design space. 
The FZ parameters are not constrained to existing materials; instead, the optimized parameters are interpreted as viscoelastic property targets for material discovery within the admissible ranges. This coupled formulation therefore enables the identification of geometry–material combinations that provide improved broadband absorption, while revealing the extent to which performance can be enhanced through material design in addition to geometric optimization.

Furthermore, SHAP-based interpretability analysis is integrated into the framework to quantify the relative influence of the material and geometric parameters, providing physical insight into the mechanisms governing broadband acoustic absorption. By jointly optimizing the material viscoelasticity and the geometric configuration while simultaneously interpreting the learned relationships, the proposed framework identifies the optimal material–structure combination and provides a deeper understanding of the factors controlling acoustic performance. To the best of the authors' knowledge, no previous study has simultaneously optimized matrix viscoelasticity and inclusion geometry while incorporating machine learning interpretability to explain the underlying design mechanisms.

The manuscript is organized as follows. Section \ref{sec:methodology} presents the methodology, including the finite element model, the fractional Zener viscoelastic formulation, the development of the deep neural network surrogate model, and the optimization framework. Section \ref{sec:Results} presents the results and discussion, beginning with a SHAP-based interpretation of the surrogate model, followed by an evaluation of the optimized geometric and viscoelastic parameters and their influence on broadband acoustic absorption. Finally, Section \ref{sec:conclusion} summarizes the main findings and conclusions of the study.

\section{Methodology} 
\label{sec:methodology}

In this study, we consider a polyurethane coating containing four cylindrical inclusions, consistent with the configuration investigated in our previous work \cite{Hansani}. The acoustic performance of the coating is first evaluated using a FEM which is explained in the next section. To enable efficient inverse design, an accelerated surrogate model is then developed to approximate the FEM predictions. Finally, this surrogate model is integrated within an optimization framework to identify the material and geometric parameters that maximize broadband acoustic absorption.

\subsection{Finite Element Model}

A two-dimensional FEM was developed using the Acoustics and Solid Mechanics modules of COMSOL Multiphysics (version 6.5) to investigate the underwater acoustic response of polyurethane (PU) coatings containing cylindrical voids. In the present work, the viscoelastic behavior of the PU matrix is represented using the FZ constitutive equation. The FZ parameters are treated as design variables, from which the corresponding frequency-dependent complex modulus (master curve) is generated and supplied as input to the FEM. This formulation enables the exploration of a wider range of material viscoelastic behavior and their influence on acoustic absorption performance. 

The modeled system consists of the cross-section of a PU matrix containing two layers of cylindrical voids, attached to a steel backing plate and submerged in water, as illustrated schematically in Fig \ref{fig:schematic}. For a detailed description of the model, including schematic representation, material properties, and parameters, readers are referred to our previous publication \cite{Hansani}.

\subsubsection{Fractional Zener (FZ) Model}
\label{sec:FZ}
To accurately represent the frequency-dependent viscoelastic behavior of the polyurethane matrix, the material viscoelasticity was modeled using the FZ viscoelastic model. Fractional viscoelastic models extend classical viscoelastic models by incorporating fractional derivatives, allowing them to capture the broad relaxation behavior of polymers \cite{ehsan, next, straps} across a wide range of frequencies. Compared with conventional integer-order models, such as the Maxwell or Kelvin–Voigt models, the FZ formulation provides improved flexibility in describing the complex modulus of viscoelastic materials.

\paragraph{Spring-pot}
Unlike the conventional models that consist of a combination of only pure elastic (spring) and pure viscous (dashpot) elements connected in series or in parallel \cite{shitikova2022models, bland2016theory, christensen_theory_1971}, fractional models incorporate an additional type of mechanical elements "spring-pot" \cite{koeller1984applications} with constitutive equation \cite{blair1944analytical, scott1951survey}: 
\[\sigma(t) = \mathbb{V} \dv[\alpha]{\gamma(t)}{t}, 0 \leq \alpha \leq 1, \]
where $\alpha$ is the order of the fractional derivative, and $\mathbb{V}$ is a “quasi-property” \cite{blair1947limitations}, which interpolates between a spring-like response in Hookean shear modulus and dashpot-like response in Newtonian viscosity, and has the units of Pa $\text{s}^{\alpha}$. Spring-pot has been shown to be superior in describing power-law relaxation behaviors such as results from fractal structures in critical gels or Rouse dynamics \cite{song2023non, M1, M2, M3,pop, M4, M5, M6}. \citet{hong2020distinct} have shown that multiblock copolymers with self-assembled hierarchical nanostructures demonstrate power-law relaxation behaviors. 

\begin{figure}[H]
\begin{center}
\includegraphics[width=.35\textwidth]{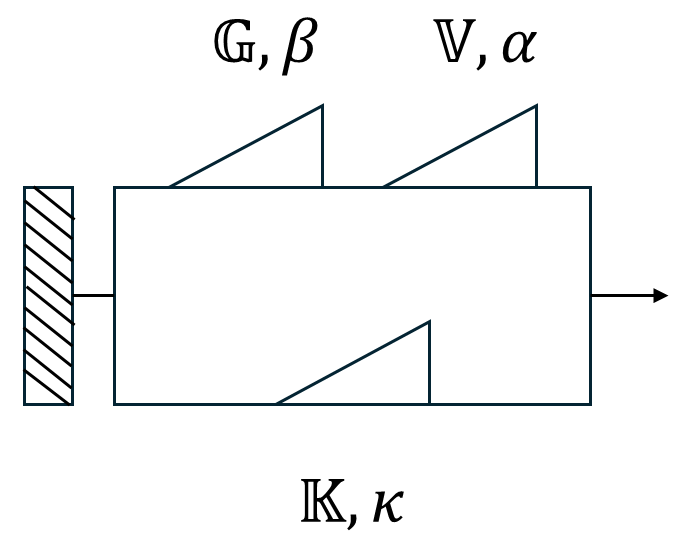}
\caption{Schematic representation of the three-element fractional Zener viscoelastic model. The model consists of three spring-pot elements characterized by the quasi-properties $\mathbb{G}$, $\mathbb{V}$, and $\mathbb{K}$, and the corresponding fractional derivative orders $\beta$, $\alpha$, and $\kappa$, respectively.}
\label{fig:FZ_model}
\end{center}
\end{figure}

Here we use a Fractional Zener model with three spring-pots (two in series and one in parallel, as illustrated in Fig \ref{fig:FZ_model}) that mathematically encompasses the viscoelastic space ranging from a single power-law (Spring-pot) to complex relaxations (Fractional Maxwell/Kelvin-Voigt), and is physically capable of spanning a broad material domain, with only 6 parameters. These qualities make it an ideal choice as the parent model for our inverse design purpose. Its universality ensures that the learning algorithm can capture the diverse responses of polyurethane metamaterials under various frequencies and strains through a single set of parameters.

\subsection{Inverse Design Framework}

The objective of this study is to optimize both the geometric configuration of the voids embedded in the PU matrix and the viscoelastic properties of the matrix in order to maximize underwater acoustic absorption. Specifically, the optimization considers the geometry and placement of cylindrical voids within the matrix slab together with the FZ parameters that characterize the viscoelastic master curve behavior of the PU material. 

\begin{figure}[H]
\begin{center}
\includegraphics[width=.99\textwidth]{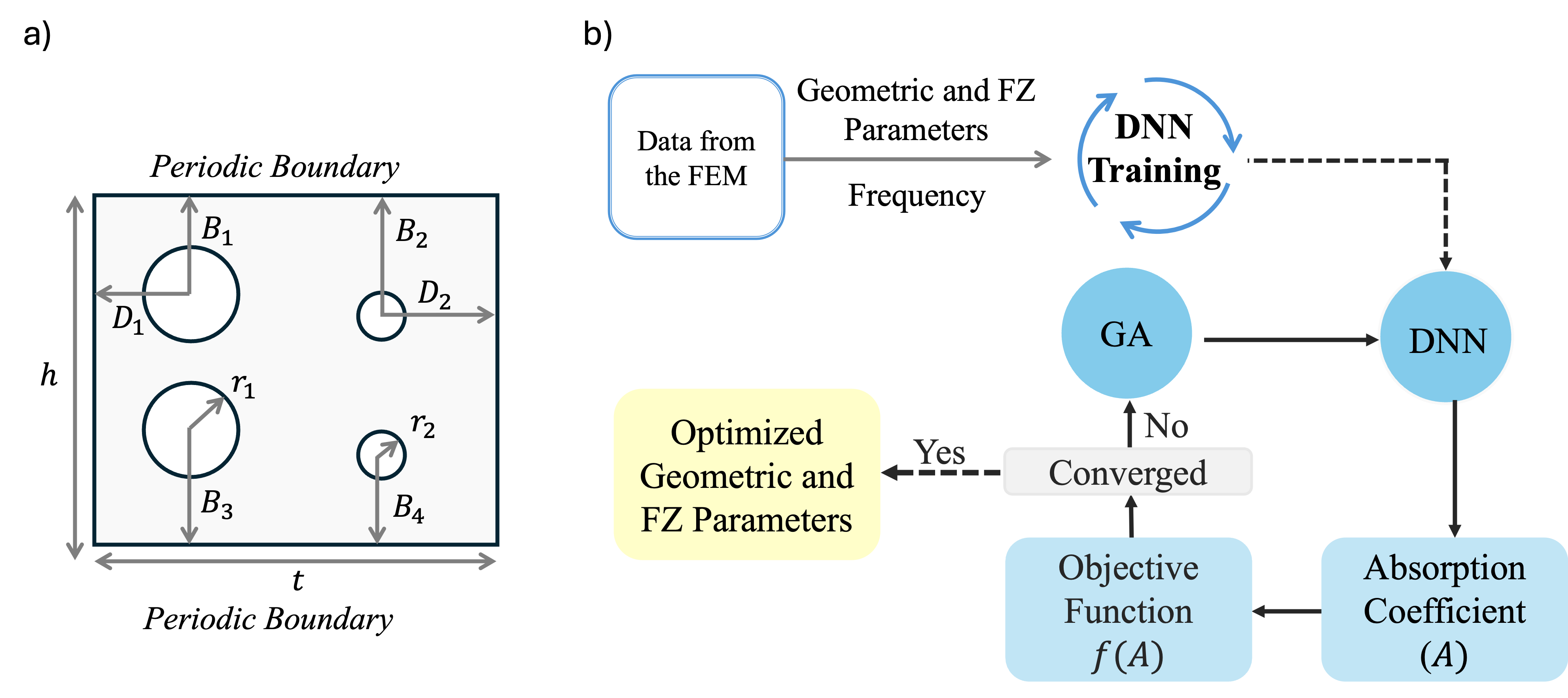}
\caption{ A) 2D schematic diagram of the unit cell of model polymer matrix composite with four cylindrical voids B) The workflow the proposed optimization framework.}
\label{fig:schematic}
\end{center}
\end{figure}

The design space includes ten independent geometric parameters describing the coating structure, such as the slab thickness, the radii of the voids, and variables defining their spatial placement, as illustrated in Fig \ref{fig:schematic}.

In addition to the geometric parameters, the optimization also considers the viscoelastic behavior of the polyurethane matrix through the FZ model described in section \ref{sec:FZ}.
The FZ model is defined by six parameters that control the elastic stiffness, viscous response, and fractional relaxation behavior of the material. These parameters collectively determine the master curve describing the storage and loss moduli of the PU matrix as a function of frequency. By incorporating these FZ parameters into the design variables, the optimization framework is able to explore not only geometric configurations but also variations in the material viscoelasticity that influence acoustic dissipation.

The lower and upper bounds of all geometric and material design variables considered in this study are summarized in Table 1. The bounds for the FZ quasi-properties $\mathbb{(G, V, K)}$ and fractional orders $(\alpha, \beta, \kappa)$ in Table 1 were informed by fits of the FZ model to the measured storage and loss modulus master curves of the three commercial polyurethanes characterized via DMA in our previous work \cite{Hansani}, with each bound extended slightly beyond the range spanned by the three fitted parameter sets to allow a modest exploration beyond the characterized materials. Each spring-pot element contributes non-negative storage and loss moduli at every frequency, and this property is preserved under the series/parallel combination of the FZ model; every parameter combination within Table 1 therefore corresponds to a physically consistent linear viscoelastic response. The optimized solution reported in Section 3.2 was confirmed to satisfy $|G^{*}(\omega)| \leq 0.89$ GPa throughout 100 Hz–10 kHz, remaining within the physically plausible range for the glassy shear modulus of polymers\cite{anti1,anti2,anti3,smiles}. 

\begin{table}[h]
		\caption{Lower and upper bounds of the values of design variables.}
		\label{table:1}
		\centering
		\begin{tabular}{ |c|c|c|  }
			\hline
			Design & Lower& Upper\\
			Variable &Bound  &  Bound\\
			\hline
			$r_1, r_2$/($mm$) &2  & 15 \\
			$D_1, D_2$/($mm$) &10  & 80 \\
			$B_1, B_2,B_3,B_4$/($mm$) &10  & 80 \\
			$h$ /($mm$)&30  & 100 \\
			$t$ /($mm$)&30  & 100 \\	
            $G$/($Pa.s^\beta$) & $10^{5.2}$ & $10^{9.2}$ \\
            $V$/($Pa.s^\alpha$) & $10^{3.5}$ & $10^{9.3}$ \\
            $K$/($Pa.s^\kappa$) & $10^{6.3}$ & $10^8$ \\
            $\alpha$ & 0 & 1 \\
            $\beta$ & 0 & 0.6 \\
            $\kappa$ & 0 & 0.2 \\
			\hline
		\end{tabular}
\end{table}

The optimization framework developed in this study is based on a GA. GA iteratively evolves a population of candidate solutions through operations such as selection, crossover, and mutation, enabling the exploration of complex design spaces.

The objective function for the GA optimization framework is defined as Equation \ref{eq1},
\begin{equation}
	\begin{aligned}	
	\text{Objective function} = \text{max}({\sum_{i=1}^N}{ a_i - p})
	\label{eq1}
	\end{aligned}
\end{equation}
where, $a_i$ is the absorption coefficient of the $i$th frequency and $N$ denotes the number of frequencies. To account for manufacturing and practical constraints, a penalty term $p$ was incorporated into the objective function to discourage infeasible design solutions. A large penalty value was assigned to candidate solutions that violate these constraints, thereby guiding the optimization process toward feasible regions of the design space. Additionally, the feasible limits of the design variables were directly incorporated into the GA by setting the lower and upper bounds for the variables presented in Table \ref{table:1}. The GA was configured with a population size of 180 and evolved for 400 iterations, resulting in a total of 72,000 objective function evaluations during the optimization.

\subsection{Accelerated Surrogate Modelling}

In this study, a DNN-based surrogate model was developed to predict the acoustic absorption coefficient of the coating system. This networks serve as computationally efficient surrogate for the FEM simulations, enabling rapid prediction of acoustic performance for a given set of geometric and FZ parameters. A multilayer feedforward neural network architecture \cite{shireen} was employed, with the ten geometric parameters (Table~\ref{table:1}), the six FZ parameters, and the excitation frequency (100 Hz–10 kHz) as inputs, and the corresponding absorption coefficient as the output.
Prior to training, all input variables were normalized to the range [0,1] to improve numerical stability and enhance network performance. The predictive performance of the neural network was assessed using the mean absolute percentage error (MAPE), which quantifies the deviation between predicted and reference FEM values. Several network architectures with different numbers of hidden layers, nodes, learning rates, and activation functions were evaluated. The final architecture was selected based on achieving the lowest prediction error while minimizing overfitting. Sigmoid activation functions were used in the hidden layers due to their stable performance and compatibility with the normalized input range. Network training was performed using the Adam optimizer, a stochastic gradient-based optimization algorithm that adapts the learning rate based on estimates of first and second moments of the gradients.

A total of 8500 randomly generated combination of geometrical and FZ parameters, within the prescribed bounds were used to run the FEM to collect data to train the DNN. For each configuration, simulations were performed over the low-frequency range of 100 Hz to 10 kHz to capture the frequency-dependent acoustic response of the coating system. The configurations were randomly divided into training and testing subsets, with 70\% of the data used for training and the remaining 30\% reserved for independent testing. Additionally, 20\% of the training data were further allocated for validation during the training process. Importantly, the split was performed at the complete design configuration level, with all frequency points associated with a given combination of geometric and viscoelastic parameters assigned exclusively to either the training or test set. Consequently, the test set contains entirely unseen design configurations, with no frequency points from these configurations used during model training. This data partitioning allowed the model performance and generalization capability to be assessed using previously unseen data.

The final neural network architecture consisted of three hidden layers with 80 neurons in each layer, which provided sufficient capacity to capture the nonlinear relationships between the input parameters and the predicted absorption coefficient. The optimal hyperparameters were determined through systematic tuning, resulting in a learning rate of 0.0015, a batch size of 150, and a total of 300 training epochs.

The performance of the trained neural network was evaluated by comparing the predicted absorption coefficients with the corresponding FEM results. The developed DNN achieved a Pearson correlation coefficient of 0.995 for the test dataset, indicating an excellent agreement between the predicted and reference values. These results demonstrate that the DNN surrogate accurately captures the nonlinear relationship between the design parameters and the acoustic absorption predicted by the FEM model.

The computational efficiency of the surrogate model was also evaluated. The average prediction time for computing the absorption coefficient over the frequency range of 100 Hz to 10 kHz, is approximately 6 ms using the DNN, whereas the corresponding FEM simulation requires about 56s on average. This corresponds to a speed improvement of approximately $9\times10^3$ times compared to the FEM simulations, significantly accelerating the optimization process.

Although DNN training required approximately 23 min, this one time cost is small compared with the computational cost of repeatedly evaluating the high-fidelity FEM during optimization.
In the present study, 8,500 FEM simulations were first performed to generate the training dataset, corresponding to approximately 5.6 days of FEM computation based on an average evaluation time of 56 s per simulation. Once the surrogate was trained, the optimization required 72,000 iterations. Performing these evaluations directly using the FEM would require approximately 46.7 days of computational time, whereas the DNN-based optimization required only approximately 7 min, with an additional 23 min for DNN training, demonstrating a substantial reduction in the overall computational cost.

\begin{figure}[H]
    \centering
	\includegraphics[scale=0.55]{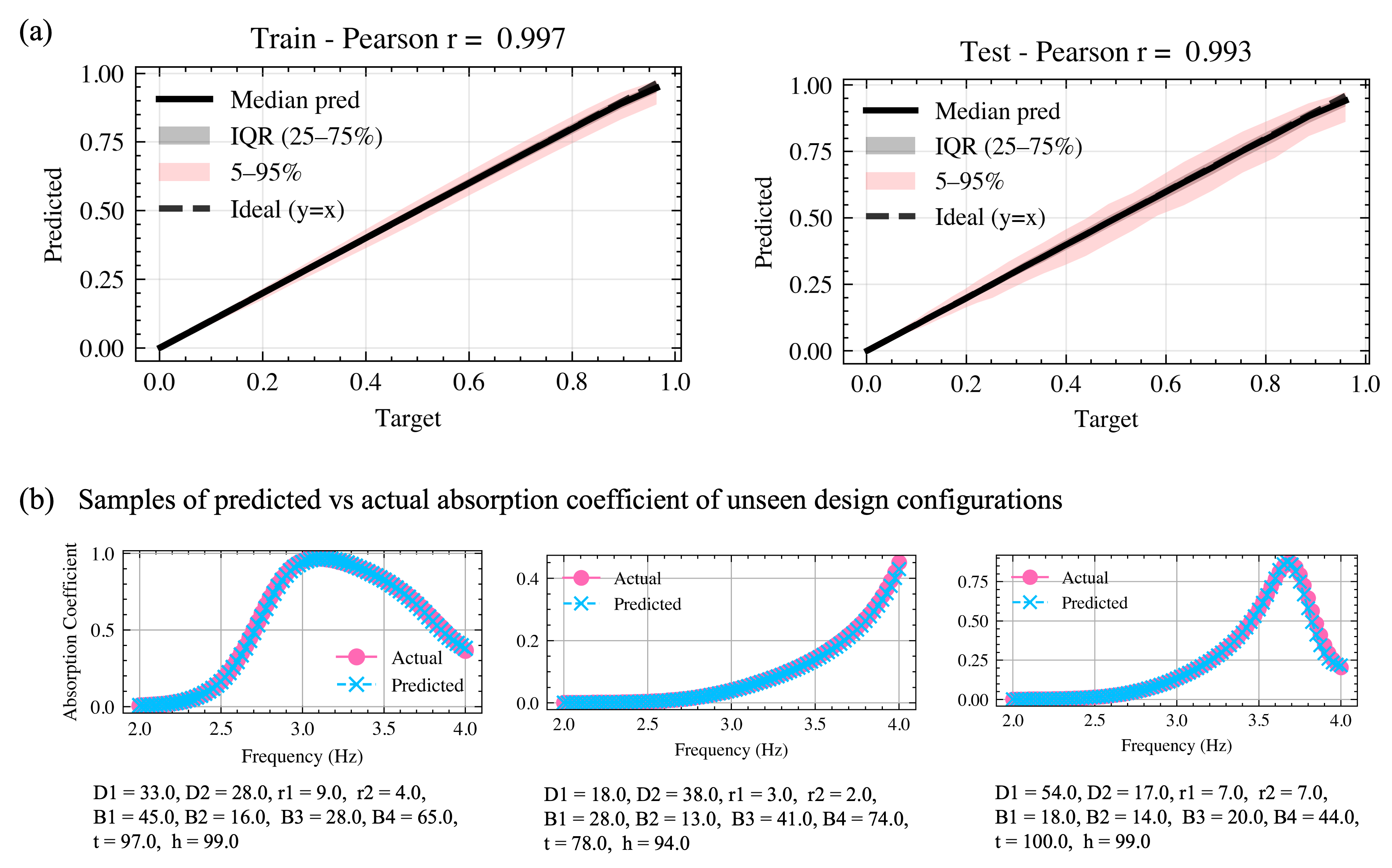}
	\caption{(a) Variation of the predicted (by DNN) and targeted (calculated from the Comsol FEM model) absorption coefficient for the training and testing data. The solid line represents the median prediction, the shaded regions denote the 25–75\% and 5–95\% prediction intervals, and the red dashed line indicates perfect agreement (y=x). The high Pearson correlation demonstrates the accuracy of the surrogate model. (b) Comparison of the predicted and FEM-calculated absorption coefficients for representative unseen design configurations from the independent test set, demonstrating the predictive capability of the DNN surrogate across the frequency range. }
	\label{fig:SHAP}
\end{figure}

\section{Results and Discussion}
\label{sec:Results}

This section presents the results and discussion that is divided into two parts. The subsection \ref{sec:SHAP_Analysis} focuses on the interpretation of the surrogate ML model using SHAP to reveal the physical influence of the viscoelastic and geometric parameters on the acoustic absorption. The subsection \ref{sec:Optimised_design} evaluates the optimized coating and the corresponding viscoelastic properties obtained from the inverse design framework.

\subsection{Interpretation of the surrogate model using SHAP}
\label{sec:SHAP_Analysis}

To understand the physical significance of the trained surrogate model, the relative influence of the material and geometric design variables on the predicted acoustic absorption is first examined through SHAP-based analysis. Figure~\ref{fig:SHAP} presents the global feature importance, and the dependence plots for the most influential design variables.
The mean SHAP values, shown in Figure \ref{fig:SHAP}(a), indicates that frequency is the most dominant factor influencing the absorption behavior, which is expected given the frequency-dependent nature of the acoustic wave propagation and viscoelastic dissipation. Among the design variables, the FZ parameters particularly $V$, $K$, and $G$ exhibit a strong influence on model predictions, followed by geometrical variables $r_2$ and $r_1$. This highlights the critical role of material viscoelasticity in governing acoustic absorption, highlighting the significance of including the FZ parameters as design variables in the optimization framework. 

The SHAP summary plot in Figure~\ref{fig:SHAP}(b) provides further insight into the direction of these influences. Higher values of $V$, $K$, and $G$ are generally associated with negative SHAP values, indicating a reduction in the predicted absorption, whereas larger values of $r_1$ and $r_2$ tend to increase the predicted absorption. These overall trends are examined in greater detail using the SHAP dependence plots shown in Figure~\ref{fig:SHAP}(c).

Figure \ref{fig:SHAP}(c) presents the SHAP dependence plots for the most influential parameters. The data are grouped into three frequency bands to facilitate interpretation of the parameter trends within narrower frequency intervals. In general, the material parameters $V$, $K$, and $G$ exhibit a negative correlation with the SHAP values.

The quasi-properties essentially govern the macroscopic baseline stiffness of the material, where decreasing their values results in a 'softer' material matrix. Consequently, the acoustic impedance of the material becomes better matched with that of the water, reducing specular reflection at the fluid-solid interface and allowing more acoustic waves to penetrate the structure. It also permits larger dynamic strains under the same incident acoustic pressure, which improves the conversion of acoustic energy into thermal dissipation. The fractional order of the isolated parallel spring-pot $\kappa$ exhibit a positive correlation with the SHAP values. Physically, $\kappa$ dictates the material's long-term memory and low-frequency asymptotic behavior \cite{schiessel1995generalized}. The positive correlation suggests that increasing $\kappa$ elevates the overall damping floor, which enhances broadband energy dissipation across the matrix material. Furthermore, the lack of obvious correlation between the fractional orders $\alpha$ and $\beta$ of the other two spring-pots and the SHAP values reflects the complex interaction between these parameters within the series branch, where the dynamic response is determined by the non-linear coupling of individual compliances. The geometric parameters $r_1$ and $r_2$ show a positive correlation.
This indicates that larger inclusions enhance resonance and scattering effects, leading to improved absorption, specifically in the low frequency range. In contrast, parameters related to void spacing and placement have relatively low influence, suggesting that they primarily contribute to fine tuning rather than dominating the acoustic response.

\begin{figure}[H]
    \centering
	\includegraphics[height=.95\textheight]{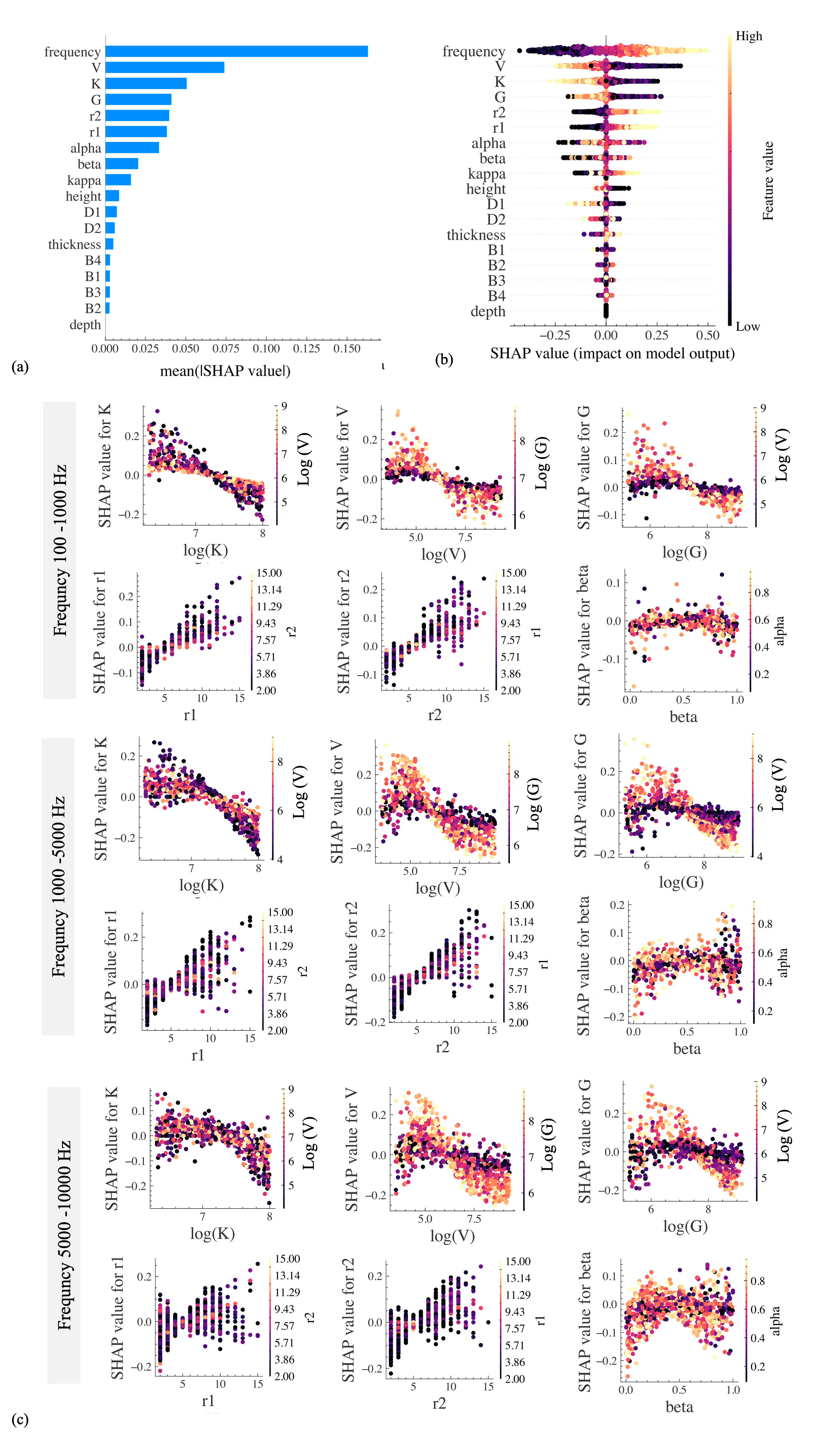}
	\caption{Summary of the SHAP analysys (a) Global feature importance, (b) Sumary plot illustrating the distribution of feature contributions, (c) SHAP dependence plots for selected key parameters. }
	\label{fig:SHAP}
\end{figure}

\subsection{Optimal Design - Evaluation of the Optimal Geometry and Viscoelastic Parameters}
\label{sec:Optimised_design}

\begin{figure}[H]
    \centering
	\includegraphics[width=.99\textwidth]{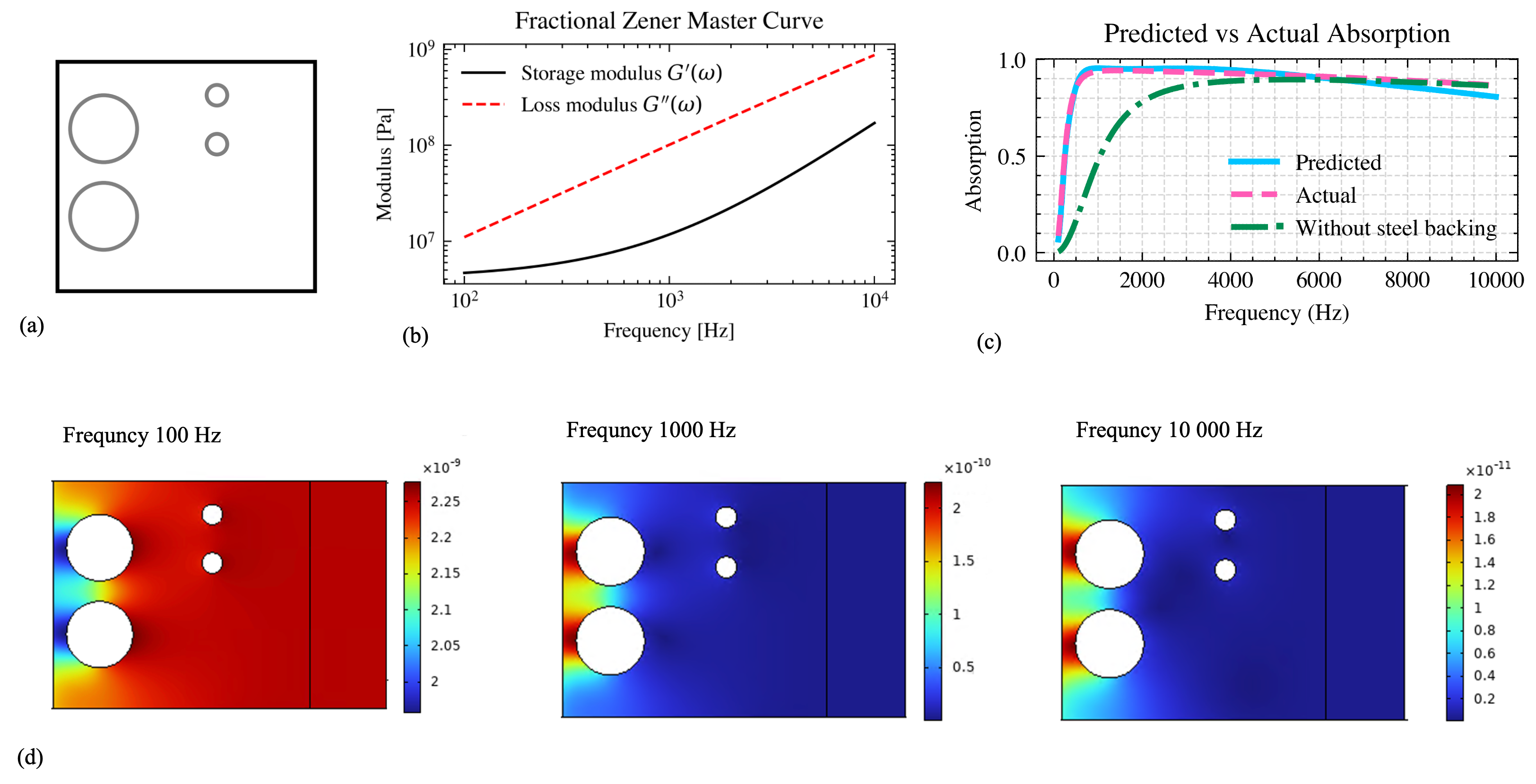}
	\caption{Results obtained from the proposed inverse design framework. (a) Optimized geometric configuration of the acoustic coating (b) Optimized fractional Zener master curve, (c) Comparison of the absorption coefficients predicted by the surrogate ML model and the FEM model, (d) Displacement of the optimized coating at selected frequencies.}
	\label{fig:Results}
\end{figure}

Figure \ref{fig:Results}(a) illustrates the optimized geometry of the coating obtained from the proposed framework. Insights from the SHAP analysis indicate that larger voids contribute positively to absorption in the low frequency range, while some smaller radii enhance absorption at higher frequencies. Consistent with these observations, the optimized design comprises a first layer of larger voids and a second layer of smaller inclusions, enabling multiple resonance mechanisms to operate over different frequency ranges and thereby achieving broadband acoustic absorption.

Figure \ref{fig:Results}(b) presents the optimized FZ master curve behavior, in which the loss modulus remains consistently higher than the storage modulus across the frequency range, indicating a dominant energy dissipation behavior in the optimized material. Classical viscoelastic theory emphasizes that for applications spanning broad frequency ranges, the integrated area under the loss curve dictates the overall damping effectiveness \cite{sperling1990sound}. This broadband dissipation is determined by the FZ model parameters, where the fractional orders account for the broad relaxation spectra to expand the absorption bandwidth, and the quasi-properties govern the dynamic stiffness. {Optimizing these material parameters in tandem with the macroscopic geometry allows for the identification of a hypothetical viscoelastic target that further fine-tunes the acoustic response. To quantify the value of this target, we compare the optimized broadband absorption score against the same objective evaluated using the previously reported optimal geometry for the best-performing measured polyurethane \cite{Hansani}, the coupled optimum achieves a 26\% improvement attributable to material design beyond currently characterized polyurethanes.  

Figure~\ref{fig:Results}(c) compares the absorption coefficient predicted by the surrogate ML model with that obtained from the FEM simulations. The two responses show excellent agreement across the entire frequency range, with only minor deviations observed at the higher-frequency end. The objective values differ only by approximately 1\%, demonstrating the high accuracy of the surrogate Ml model in capturing the acoustic behavior of the system.

Figure~\ref{fig:Results}(d) illustrates the displacement fields of the optimized metamaterial coating at selected frequencies, providing further insight into the underlying absorption mechanisms. The low-frequency absorption peak at 100 Hz is primarily associated with the Fabry–Pérot-type resonance, arising from multiple reflections between the void layers and the steel backing. This is evidenced by the relatively high displacement observed near the backing layer, indicating strong wave interaction and energy trapping within the structure. 
In contrast, at high frequencies, the displacement field shifts toward the incident side of the coating, indicating that the high absorption in the 5–10 kHz range is dominated by local resonance and scattering effects induced by the void inclusions. 

To further examine the role of the steel backing, the absorption response without the backing layer is also shown in Fig.~\ref{fig:Results}(c). In the absence of the backing, the low-frequency peak disappears, while the high-frequency absorption remains largely unchanged. This confirms that the enhanced low-frequency absorption is predominantly driven by the steel backing-induced interference.

At higher frequencies, the displacement fields reveal that the maximum deformation shifts toward the incident side of the coating, indicating that absorption is mainly governed by interactions between the incident waves and the inclusions, including scattering and localized resonance. These mechanisms are less dependent on the backing layer, further highlighting the distinct physical origins of the low and high frequency absorption.

The acoustic mechanisms reported in this study are established under a common set of assumptions: Periodic boundary conditions in the y direction on an infinite array of units, normal-incidence plane-wave excitation, a single flat steel-air backing, ambient pressure and room temperature, consistent with the validated FEM framework of \cite{Hansani}. Hydrostatic pressure and structural feasibility have been explicitly assessed in our previous work \cite{Ding2025} for the same three commercial polyurethanes using a coupled deformation–acoustic finite element framework: that work found that designs optimized without pressure can lose substantial low-frequency performance at depth, and that void radii must be constrained by material stiffness to prevent collapse under pressure. Extending the framework of \cite{Ding2025} to the coupled viscoelastic–geometric design space introduced in this work is therefore identified as a priority for future work.

\section{Conclusion}
\label{sec:conclusion}
This study presents an inverse design framework for broadband acoustic metamaterial coating through the simultaneous optimization of viscoelasticity of the polymer matrix and geometric parameters associated with inclusions. A DNN surrogate model was developed to accurately approximate the computationally expensive FEM, achieving high predictive accuracy while providing a significant reduction in the computational cost of iterative optimization. The surrogate model was integrated with a genetic algorithm to efficiently explore the high-dimensional design space, including both geometric variables and FZ constitutive model parameters, representing the viscoelastic behavior of the matrix polymer.
The SHAP based interpretability analysis revealed that the acoustic performance is governed by a coupled interaction between material viscoelasticity and geometric features. In particular, softer viscoelastic properties and larger inclusion sizes were found to enhance absorption, while optimal damping behavior was necessary to balance resonance and dissipation mechanisms.
The results further showed that low frequency absorption is primarily driven by steel backing-induced resonance mechanisms, whereas high-frequency absorption is governed by inclusion-based scattering and local resonance effects. The proposed framework achieved accurate prediction and efficient optimization, with the surrogate ML model providing results within 1\% of the high-fidelity FEM simulations while reducing computational time by $9\times10^3$.

More broadly, this study demonstrates that combining interpretable machine learning with constitutive material optimization provides a scalable and efficient framework for the inverse design of acoustic metamaterials. The proposed approach enables the simultaneous optimization of material viscoelasticity and structural geometry, offering a systematic route toward identifying tailored acoustic performance targets that go beyond what is achievable with currently available polyurethane formulations. The optimized viscoelastic parameters identified through this framework describe a hypothetical property target. Substantiating this target experimentally is left for future work.

\section*{Conflict of Interest}
Authors have no conflict of interest to declare. 

\section*{Funding}
This research did not receive any specific grant from funding agencies in the public, commercial, or not-for-profit sectors.

\section*{Ethics Approval and Consent to Participate}
Not applicable

\section*{Declaration of generative AI and AI-assisted technologies in the manuscript preparation process.}
During the preparation of this work the author(s) used ChatGPT to code, and edit the manuscript. After using this tool/service, the author(s) reviewed and edited the content as needed and take(s) full responsibility for the content of the published article.

\section*{Replication of results}
Source code and data may be obtained from the corresponding author upon reasonable request.

\printcredits

\bibliographystyle{model1-num-names}

\bibliography{References}



\end{document}